\documentclass[11pt,letterpaper]{article}
\usepackage[margin=1in]{geometry}
\usepackage[T1]{fontenc}
\usepackage[utf8]{inputenc}
\usepackage{lmodern}
\usepackage{graphicx}
\usepackage{booktabs}
\usepackage{array}
\usepackage{amsmath,amssymb}
\usepackage{xcolor}
\usepackage{hyperref}
\usepackage{enumitem}
\usepackage{microtype}
\hypersetup{
  colorlinks=true,
  linkcolor=blue,
  citecolor=blue,
  urlcolor=blue,
  pdftitle={AgentSession: A Session Protocol for Low-Overhead LLM Agent Serving},
  pdfauthor={Di Hu, Yige Xue, Shan Yang, Xinwei Zheng},
  pdfsubject={LLM agent serving, prefix caching, session protocol, SGLang},
  pdfkeywords={LLM serving, prefix caching, agent sessions, KV cache, SGLang, Qwen4, A100}
}
\setlist{nosep,leftmargin=1.2em}
\newcommand{\sys}{AgentSession}
\title{\sys: A Session Protocol for Low-Overhead LLM Agent Serving}
\author{Di Hu\thanks{Corresponding author. Email: \texttt{812791840@qq.com}}\quad
Yige Xue\quad Shan Yang\quad Xinwei Zheng\\[4pt]
}
\date{}

\begin{document}
\maketitle

\begin{abstract}
LLM agents run long append-only trajectories that add a few hundred tokens to an unchanged prefix each turn, yet the serving boundary treats every turn as an independent request: harnesses resend the growing transcript, gateways re-render and re-tokenize it, and engines reuse KV prefixes without a session-level contract for deltas, lifetime, admission, or safe resynchronization. We present \sys{}, a session protocol for low-overhead agent serving that makes an agent conversation a first-class serving object over existing prefix-cache primitives. It defines canonical message deltas (including tool-call JSON), ContextLease lifecycle, engine-native suffix splicing, strict token-echo verification and deterministic resync, and harness adapters over a canonical system definition. On one A100 80GB with Qwen4-35B-A3B BF16, \sys{} cuts 38k client wire $72.2\times$ (121.7 KB to 1.69 KB), engine request body $34.1\times$, and median TTFT $35.1\%$ (390.0 to 253.2 ms); on the first 20 BFCL v4 multi-turn tasks it cuts protocol wire $35.5\times$ with 252/252 delta requests state \texttt{ok} and zero errors or resyncs; pi 1.12.0 cuts delta-turn wire 3.1--101.6$\times$; and C=1--4/12k shared-prefix fleets cut batch wall 1.70--2.52$\times$ and full-turn TTFT 3.51--5.55$\times$. These gains come from the protocol layer; decode and tool execution remain complementary.
\end{abstract}

\section{Introduction}
LLM agents---coding assistants, tool-using chat assistants, and API-calling workflows---operate in loops: they call a language model, execute tools, append the results, and repeat. Across turns, the prompt is dominated by an unchanged token prefix while only a few hundred tokens are appended. Serving engines already share KV blocks for matching token prefixes (RadixAttention, session-radix KV) \cite{zheng2024sglang,kwon2023vllm}, but the serving interface remains request-oriented: an OpenAI-style request carries the full transcript, the client resends and re-serializes growing history, the gateway re-renders and re-tokenizes it, and the server exposes no session-level lifecycle for leases, timeouts, budget admission, priority, fork, or deterministic fallback when history is compacted or rewritten.

We frame this gap as a protocol problem rather than only a caching problem. Agent serving lacks a session protocol between the harness and the engine: a machine-readable definition of what a session is, which message changes form a valid delta, how the canonical token prefix is reconstructed and verified, how long the associated KV state lives under budget pressure, and how a client safely resynchronizes when the prefix changes. We present \sys{}, such a protocol layer over existing prefix-cache primitives. Its goal is to remove the recurring burdens of multi-turn agent serving---repeated transcript transmission and serialization, redundant gateway rendering and tokenization, unmanaged KV lifetime and eviction, and unsafe reuse after history rewrite---while leaving decode and tool execution untouched. Decode-kernel optimization is complementary and outside the protocol's scope.

This paper makes three contributions:
\begin{itemize}
\item \textbf{AgentSession protocol}: a machine-readable contract for message-level deltas, canonical tool-call JSON, ContextLease lifecycle (TTL, budget, priority, tombstone, journal, fork), canonical reconstruction, order/error semantics, protocol modes, a harness adapter contract, and five invariants over existing prefix-cache primitives.
\item \textbf{Engine-native splicing and safe verification}: a native mode that sends only suffix token ids with session epoch/rid/offset, a strict mode that verifies local reconstruction and engine token echo, and deterministic full-resync fallback when a request is not append-only (a negative or rewound offset is never continued natively).
\item \textbf{Evaluation}: a Qwen4-35B-A3B single-A100 study of burden reduction across wire bytes, gateway control plane, KV/fleet startup, BFCL traffic, pi trajectories, and token-level gates.
\end{itemize}

\section{Background and Motivation}
\subsection{Radix prefix trees and session reuse}
SGLang's RadixAttention maintains a radix tree over token id sequences so requests sharing an exact prefix reuse KV blocks \cite{zheng2024sglang}; vLLM's paged KV cache provides the block allocator underneath \cite{kwon2023vllm}. Session-radix adds reference pinning and open/close lifecycle, and internal session parameters let a request continue from a previous request id at a token offset. Provider APIs expose prefix caching through explicit breakpoints or cache keys \cite{openai2024promptcaching,anthropic2024promptcaching}, and conversation-state APIs keep server-side history \cite{openai2025conversationstate}. These mechanisms provide storage and reuse primitives, but not a message-level serving contract: they do not define what changed since the last turn, whether a delta is append-only, whether tools/templates are identical, how long KV lives under budget pressure, or how a client safely resynchronizes after history compaction or rewriting.

Beyond GPU decode, gateway control-plane work (JSON validation, template rendering, tokenization) scales with prompt length. Native splicing and gateway token-prefix caching attack that cost; they are orthogonal to prefix-aware kernel implementations and to \emph{non-prefix} KV reuse such as CacheBlend \cite{yao2025cacheblend} or KV compression and streaming such as CacheGen \cite{liu2024cachegen}.

\begin{figure}[t]
\centering
\includegraphics[width=0.94\textwidth]{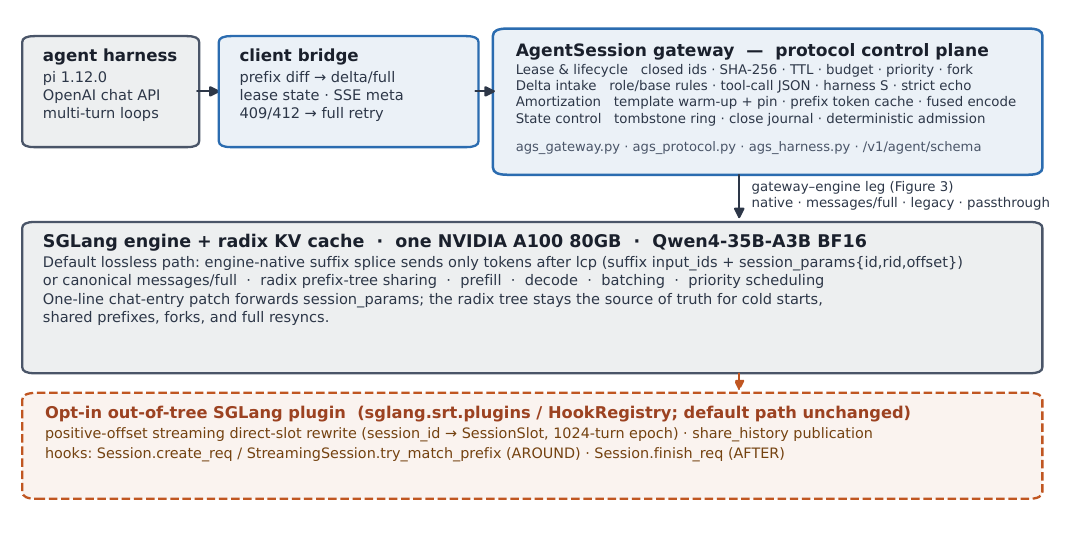}
\caption{\sys{} system architecture and implementation boundaries. The harness talks to a thin client bridge that converts append-only turns into deltas; the gateway enforces the protocol (lease lifecycle, intake rules, canonical tool-call JSON, verification, and prefix amortization) and selects a gateway--engine mode (Figure~\ref{fig:modes}). The engine runs native suffix splicing through a one-line patch or canonical messages/full, while the streaming direct-slot rewrite and \texttt{share\_history} live in an opt-in out-of-tree plugin.}
\label{fig:arch}
\end{figure}

\section{AgentSession Protocol}
\subsection{Relationship to the prefix tree and invariants}
The protocol does \emph{not} replace or modify the radix tree algorithm. It is a control plane that assumes exact token-prefix equivalence and makes KV reuse safe. Five invariants define the contract:
\begin{itemize}
\item \textbf{I1 (append-only delta).} A delta contains only assistant/user/tool messages appended to the parent lease; system/developer messages are rejected, and tool/template/tokenizer/base changes force a full resync.
\item \textbf{I2 (token equivalence).} In strict mode, locally stitched delta tokens equal a full render of the transcript; for pre-tokenized requests, the engine echo must match the expected prompt token hash and length.
\item \textbf{I3 (epoch isolation and commit-then-close).} Native continuation uses a single epoch; old engine sessions close only after the new request commits, so a failed request preserves the parent KV session.
\item \textbf{I4 (lease binding).} A ContextLease records the canonical token length and SHA-256, parent lease, message count, template/tokenizer/tool fingerprints, and expiry; requests with stale, expired, or foreign leases are rejected with actionable 409/412 errors.
\item \textbf{I5 (bounded, monotone lifetime).} A rewound offset is never continued natively; TTL, protected token budgets, deterministic victims, tombstones, and a pending-close journal bound resource lifetime.
\end{itemize}
The engine radix cache maps exact token prefixes to KV blocks and retains prefix nodes across requests; session lifetime and pinning are layered on top by ContextLease and engine session reference tracking. The radix cache remains necessary for first-turn/cold starts, cross-session/template prefixes, forks, full resyncs, streaming fallbacks, and the default non-streaming path; a streaming session slot only bypasses tree traversal for same-session continuation.

\begin{figure}[t]
\centering
\includegraphics[width=\textwidth]{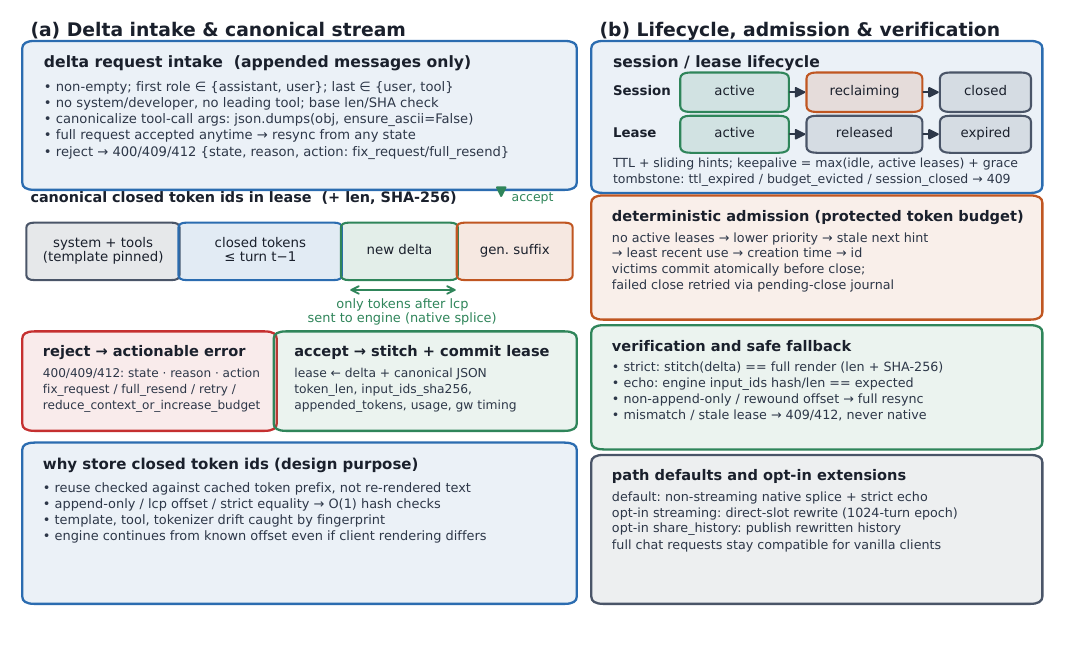}
\caption{Protocol mechanics. (a) Delta intake rules, the canonical closed token ids stored in the lease (pinned template/tools/tokenizer prefix, closed tokens, new delta, generation suffix), the reject/accept paths, and why storing closed ids makes reuse checks O(1). Native splicing sends only tokens after the longest common prefix. (b) Session and lease lifecycles, deterministic admission under a protected token budget, verification gates, safe fallback to full resync, and default versus opt-in path extensions.}
\label{fig:protocol}
\end{figure}

\subsection{Canonical token stream, message deltas and text compatibility}
Figure~\ref{fig:protocol}(a) summarizes delta intake. A lease stores the \emph{canonical closed token ids} of the transcript---rendered under a pinned chat template, tool schema, and tokenizer fingerprint---together with its length, SHA-256, and message count. Storing closed tokens rather than only messages is what makes reuse safe: the gateway can check that a delta is append-only against the exact prefix the engine cached, compute the suffix offset for native splicing, and verify strict re-render equality, without re-rendering or re-tokenizing the full transcript on every turn. It also catches template, tool, or tokenizer drift by fingerprint instead of silently shifting token positions.

A delta request supplies only appended messages; the gateway enforces the role, emptiness, and base length/SHA rules in Figure~\ref{fig:protocol}(a) and otherwise returns an actionable 409/412 that triggers a full resync. Full requests carry the whole transcript and may resynchronize any state. The response reports \texttt{token\_len}, \texttt{input\_ids\_sha256}, \texttt{appended\_tokens}, usage, and gateway micro-timings. \sys{} extends chat completions rather than replacing it: full ordinary text messages remain valid, deltas carry only appended message/tool-call records, and pre-tokenized \texttt{input\_ids} is optional on the gateway--engine leg. In strict mode the gateway additionally checks that locally stitched delta tokens equal a full render and optionally requires the engine to echo the exact input token ids; the echo invariant is essential because a frontend that silently ignores \texttt{input\_ids} can otherwise return a wrong answer whose token count coincides with the reconstructed prompt.

\paragraph{Canonical tool-call arguments.}\label{sec:canonical}
Assistant \texttt{tool\_calls[].function.arguments} JSON differs across renderers: parsing and re-serializing with default spacing changes the token count versus the raw compact string (JavaScript clients such as pi use compact \texttt{JSON.stringify}; a nested edit argument can differ by 6 tokens). The gateway therefore canonicalizes every assistant tool-call argument as \texttt{json.dumps(obj, ensure\_ascii=False)} before lease storage, stitching, and dispatch; invalid JSON is rejected with 400 \texttt{render\_failed}. This rule is part of the wire contract.

\subsection{Lifecycle, admission and scheduling}
Figure~\ref{fig:protocol}(b) shows session states (\texttt{active}, \texttt{reclaiming}, \texttt{closed}), lease states (\texttt{active}, \texttt{released}, \texttt{expired}), and deterministic admission under a protected token budget. TTL follows the session default and sliding hints; keepalive is the maximum of the idle deadline and all active lease expirations plus a grace period. A tombstone ring records reclaim reasons (\texttt{ttl\_expired}, \texttt{budget\_evicted}, \texttt{session\_closed}) so clients receive actionable 409 responses. Admission selects and commits victims atomically before any close, retrying a failed engine close through a pending-close journal. Priority values (background=0, normal=1, interactive=2) are forwarded to the engine scheduler \cite{sun2024llumnix}.

\subsection{Protocol modes}
\begin{figure}[t]
\centering
\includegraphics[width=0.96\textwidth]{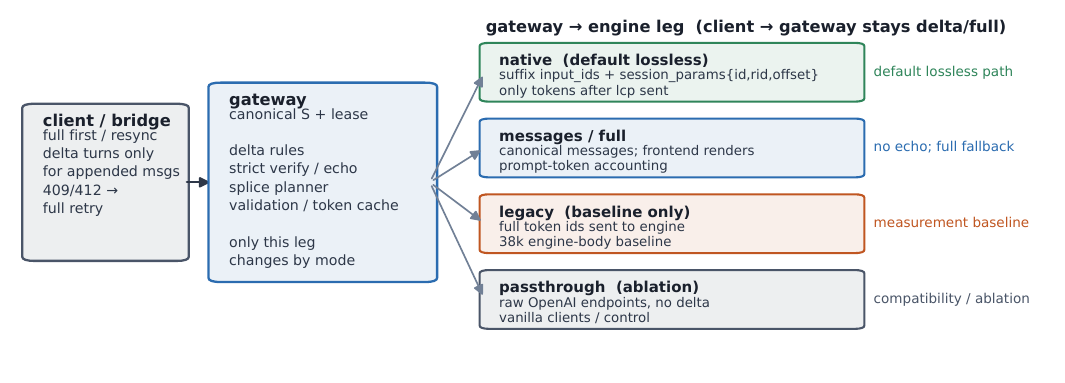}
\caption{Protocol modes. The client--gateway leg always carries full requests or message deltas; only the gateway--engine leg changes. Native is the reference lossless path with strict verification used in our evaluation; messages/full provides a frontend-rendered fallback; legacy and passthrough are measurement/compatibility baselines.}
\label{fig:modes}
\end{figure}

Figure~\ref{fig:modes} draws the four gateway--engine modes; only this leg changes, while clients still send full requests or deltas to the gateway and fall back to full on first turn or resync. \emph{Native} sends suffix token ids with \texttt{session\_params}; \emph{messages/full} sends canonical messages with prompt-token accounting; \emph{legacy} sends full token ids and serves as the 38k engine-body baseline; \emph{passthrough} uses raw OpenAI endpoints for ablation. Clients that do not use delta remain fully compatible because full text chat requests are accepted unchanged. The client-wire baseline is full OpenAI messages (121.7 KB at 38k).

\subsection{System definition point and harness adapter contract}
All prefix reuse, lease validity, and splice safety are defined relative to a canonical system definition $S$: leading system messages, ordered tool schemas and tool choice, template/tokenizer fingerprints and generation suffix, delta rules, engine mapping, ignored client fields, and a per-adapter quality gate. A harness adapter must map its native system/tools/messages into the same $S$ without unaccounted tokens; any fingerprint mismatch returns 409/412 and forces full resync. The gateway exposes profiles via \texttt{GET /v1/agent/harnesses} and \texttt{/schema}; \texttt{POST /v1/agent/templates} accepts a \texttt{harness} profile and returns separate input-side \texttt{definition\_sha256} and server-rendered \texttt{rendered\_sha256} fingerprints alongside \texttt{prefix\_token\_len}/\texttt{prefix\_sha256}, without changing existing template/tools/prefix fingerprints. Template warm-up, system-prefix token caching, delta leases, native splice, and the streaming plugin are therefore harness-extensible subject to each adapter's quality gate.

\subsection{Scope and trust assumptions}
The reference deployment assumes trusted loopback/private clients: it has no authentication, TLS, tenant isolation, or crash-recovery daemon, and SHA-256 prefix checks detect accidental mismatch rather than adversarial collisions. Gateway leases use random identifiers within that trusted namespace; multi-tenant deployments must add an authenticated proxy, namespace partitioning, and adapter-side stripping of volatile metadata.

\section{Implementation}
Figure~\ref{fig:arch} shows the system architecture and where the protocol touches the serving stack. The reference gateway is a threaded Python HTTP server chosen for rapid protocol iteration; its contract is language-neutral and exposed via \texttt{/v1/agent/schema}, with health, stats, and reaper endpoints and a separate \texttt{ags\_protocol.py} module defining the error table, delta rules, native rules, canonicalization, hashing, and JSON encoding. Gateway CPU overhead is measured and included in all delta results. A small Node client bridge hooks pi's OpenAI-completions path, maintains per-session lease state, converts append-only requests to deltas, captures the lease from the trailing SSE meta chunk, and transparently retries a 409/412 with a full request; an equivalent language-neutral shim is used for benchmark clients (Section~\ref{sec:eval}).

The only core engine diff is a one-line patch that forwards \texttt{session\_params} from the chat request. The gateway plans native continuation when the parent lease has an engine rid in the current epoch: \texttt{offset} is the longest common prefix of (parent closed ids + generation suffix) and the new prompt, i.e., $\mathrm{lcp}(\texttt{parent\_closed\_ids} + \texttt{gen\_suffix}, \texttt{new\_prompt\_ids})$, and only tokens after \texttt{offset} are transmitted. Epochs rotate on full requests, lazily on forks when a branch continues, and on a max-turn bound; old epochs close only after commit. Append-only delta construction cannot express rewind, so compaction is converted to full by the bridge, and the planner enforces a defense-in-depth lower bound (continuation only when $\mathrm{offset} \ge \text{len}(\texttt{parent\_closed\_ids})$). The opt-in positive-offset streaming rewrite and \texttt{share\_history} are implemented as an out-of-tree plugin loaded through the official \texttt{sglang.srt.plugins} entry point and \texttt{HookRegistry} (two AROUND hooks: \texttt{Session.create\_req} and \texttt{StreamingSession.try\_match\_prefix}; one AFTER hook: \texttt{Session.finish\_req}); the default path stays on non-streaming native splicing.

\paragraph{Artifact availability.}
The reference implementation, the out-of-tree SGLang plugin, benchmark scripts, and this paper's source are maintained at Github; the repository will be made public with this paper.

\section{Evaluation Setup}
\label{sec:eval}
All serving experiments use \texttt{Qwen/Qwen4-35B-A3B} BF16 (35B total, 3B active; hybrid Gated DeltaNet and sparse attention, 20B n-gram PLE table, 2B MTP head) on one NVIDIA A100 80GB PCIe (SM80) with \texttt{sglang:v1.0.1-cu130}, TP=1, and loopback networking. SGLang keeps 66.7 GB of the 113.6 GB checkpoint on GPU and offloads the 38 GiB PLE table to host pinned memory, leaving 111,040 KV tokens and 31 mamba state slots (\texttt{max\_running\_requests}=6). We use 40,960 context, \texttt{tool-call-parser qwen4}, \texttt{enable\_thinking=false}, \texttt{--chunked-prefill-size 4096}, and disabled prefill CUDA-graph capture. Steady decode is 46.5--50 ms/token; cold 38k prefill takes 2.81--2.83 s. All timings are medians unless noted; network results measure serialization/engine-body bytes and loopback latency. Baselines: (B1) cold unique full resend without prefix seed, (B2) full resend with standard SGLang prefix caching, and (B3) delta-native splicing through \sys{}.

\paragraph{Workloads.}
We use BFCL v4 \texttt{multi\_turn\_base} \cite{patil2025bfcl} (first 20 tasks, fixed id order, temperature 0.001, one run per arm; official tool simulator) as a traffic/tool-call workload rather than a scoring benchmark. Full resend (B2) sends standard OpenAI chat requests directly to the engine through a logging pass-through proxy, bypassing the gateway. The delta arm (B3) uses the same engine and tool parser with an OpenAI-compatible shim that converts append-only requests to deltas with lease replacement and native suffix splicing; gateway CPU overhead is charged to the delta arm. Trajectories diverge at temperature 0.001, so fresh-token and wall comparisons are workload observations.

Real pi 1.12.0 runs use a 2-line provider hook invoking the delta bridge (3 repeats $\times$ 2 arms). Cold-start fleets run $C=1$--$4$ concurrent sessions sharing a 12k-token system prompt with a unique salt per round (two repeats per $C$), comparing no prefix seed against template warm-up plus a gateway token-prefix cache; a C=4 single-factor ablation (three repeats) toggles the gateway cache via \texttt{--no-token-prefix-cache}. Protocol gates cover 14 scenarios/284 checks plus edge-case, lifecycle, bridge, and harness-contract suites using a local Qwen-family tokenizer fixture; strict re-render checks at 38k cover Qwen4 delta turns (C and E).

\section{Results}
\subsection{Per-turn transport and staging burden at 38k}
At 38k context on Qwen4-35B-A3B (medians of 2 rounds $\times$ 2 turns), a full direct request (A) carries 121.7 KB and reaches 390.0 ms median TTFT (391.1 ms total). With gateway delta and pre-tokenized minimal messages (C), client wire drops to 1.69 KB ($72.2\times$), native splicing cuts the engine body from 121.8 KB (through gateway) to 3.56 KB ($34.1\times$), and median TTFT drops to 253.2 ms ($-35.1\%$; total 325.0 ms). Cold state 0 at 38,410 tokens takes 2,812 ms TTFT. The gateway adds 52.8 ms to full-message TTFT (B: 442.9 vs.\ A: 390.0 ms), with internal resolve/stitch phases 46.5/44.7 ms; a delta turn sending full engine-rendered messages (E: 383.1 ms) or full messages with pre-tokenized ids (D: 324.6 ms) shows that both wire bytes and engine-side rendering/tokenization matter. Strict re-render checks on Qwen4 pass for C and E delta turns (38,880 $\rightarrow$ 39,348/39,334 tokens; 45--48 ms verification; echo disabled).

\subsection{BFCL multi-turn workload}
BFCL v4 \texttt{multi\_turn\_base} (first 20 tasks, fixed order) yields 257 full-arm versus 252 delta-arm LLM requests (20 initial full and 232 deltas) because trajectories diverge. Median protocol wire drops from 25,379 B to 714 B ($35.5\times$; aggregate 6.35 MB$\rightarrow$0.61 MB, $10.4\times$); the delta-arm p95 wire is 22.0 KB because initial requests stay full. Median engine body is 25.4 vs.\ 22.8 KB (tool schemas remain), median fresh prefill 100 vs.\ 96.5 tokens, and median request latency 2926 vs.\ 2647 ms (Table~\ref{tab:bfcl}); decode dominates, so wall is an observation, not a claimed speedup. The full arm records 256/257 successful requests (one engine 500); the delta arm records 252/252 state \texttt{ok} with zero errors or resyncs.

\begin{table}[t]
\centering
\footnotesize
\setlength{\tabcolsep}{3.2pt}
\caption{BFCL v4 \texttt{multi\_turn\_base} first 20 tasks on Qwen4-35B-A3B (traffic workload; temperature 0.001, trajectories diverge). B2 full resend vs.\ B3 \sys{}. Wire/body are median bytes per LLM request; fresh = prompt minus cached tokens; ok/err/resync over HTTP requests.}
\label{tab:bfcl}
\begin{tabular}{@{}lrrrrrrr@{}}
\toprule
Arm & Req & Wire B/req & Body B/req & Fresh tok & Req ms & Wall s & ok/err/resync \\
\midrule
Full resend (B2) & 257 & 25.4K & 25.4K & 100 & 2926 & 38.17 & 256/1/0 \\
\sys{} (B3) & 252 & 0.71K & 22.8K & 96.5 & 2647 & 39.09 & 252/0/0 \\
\bottomrule
\end{tabular}
\end{table}

\subsection{Real harness validation: pi 1.12.0}
On Qwen4-35B-A3B, all 18 runs complete (3 repeats $\times$ 2 arms); all 40 delta-arm requests (9 initial full and 31 delta turns) return HTTP 200 with valid leases and no gateway errors. Delta-turn wire is 3.1--12.1$\times$ smaller at 1.4k, 28.8--78.7$\times$ at 14k, and 38.8--101.6$\times$ at 23k (cumulative 3.1$\times$/4.8$\times$/4.8$\times$). Wall is decode/tool-bound (medians 14.34 vs.\ 11.48 s, 14.60 vs.\ 14.55 s, 40.10 vs.\ 17.15 s), so we claim wire reduction, not wall speedup. The real harness also motivates canonical tool-call JSON (Section~\ref{sec:canonical}).

\subsection{Cross-session prefix seeding and gateway tokenization cache}
\begin{figure}[t]
\centering
\includegraphics[width=0.92\textwidth]{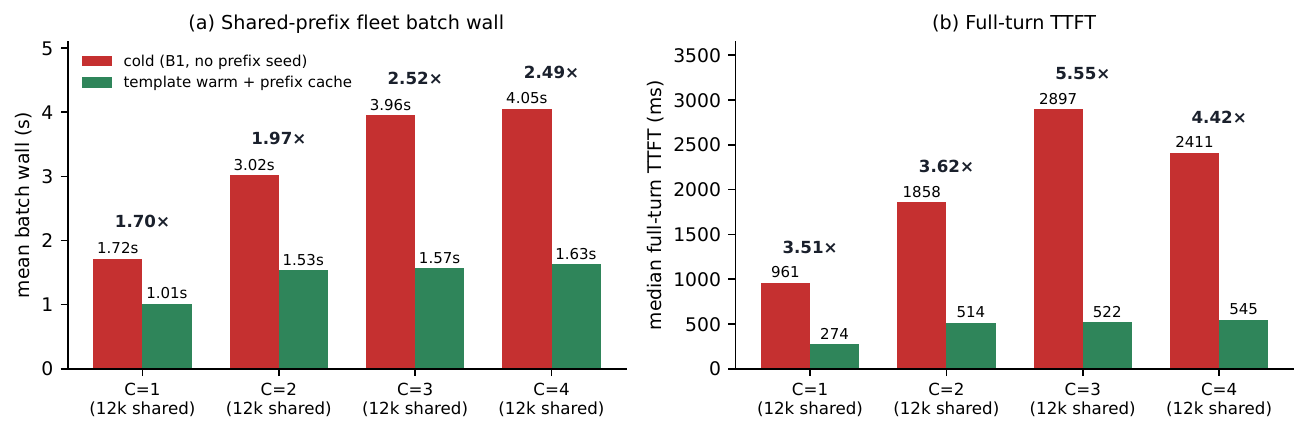}
\caption{Qwen4-35B-A3B C=1--4/12k shared-prefix fleets (2 repeats $\times$ C sessions; unique salt per round). (a) Mean batch wall and (b) median full-turn TTFT, cold (B1) vs.\ template warm-up plus gateway prefix cache. All requests state \texttt{ok}; cold rounds reuse 448 leading cached tokens and each C=4 cold round can reuse 12,416 tokens after a peer prefills; template-prime time is excluded.}
\label{fig:fleet}
\end{figure}

When sessions share a long system context, the radix tree still requires warming the shared prefix and re-tokenizing full prompts in the gateway. On $C=1$--$4$ fleets sharing a 12k-token system prompt (unique user question per session, two delta turns, two repeats; Figure~\ref{fig:fleet}), no prefix seed (B1) gives mean batch wall 1.719/3.017/3.955/4.054 s and median full-turn TTFT 961.4/1857.5/2896.8/2410.6 ms; template warm-up plus a render-verified gateway system-prefix tokenization cache reduce these to 1.014/1.534/1.568/1.627 s and 274.2/513.7/522.0/544.8 ms ($1.70$--$2.52\times$ wall, $3.51$--$5.55\times$ TTFT), with all requests state \texttt{ok}. Template warm-up is exposed as \texttt{POST /v1/agent/templates}. A C=4 single-factor ablation attributes the gain mainly to template warm-up (cold 3.981 s/2,903 ms $\rightarrow$ 1.642 s/503 ms, $2.42\times$/$5.78\times$) with the tokenization cache secondary (1.545 s/480 ms, $1.06\times$/$4.6\%$). Bounds appear under Threats.

\subsection{Token-level correctness and edge-case gates}
The strict lossless gate covers 14 scenarios with 284 checks: default and native pass 284/284; opt-in streaming passes 282/284, the two completion mismatches arising from an exact 0.0-nat top-1/top-2 tie in one BF16 scenario (deterministic across four runs). Adding \texttt{share\_history} to the streaming rewrite passes 284/284 in three runs. On Qwen4, strict local re-render checks at 38k pass on four delta turns (C and E; 38,880 $\rightarrow$ 39,348 and 39,334 tokens; echo disabled). Unit suites pass 15/15 edge cases, 11/11 lifecycle tests, harness-contract checks, and bridge tests including 409/412 retry, tool-change fallback, and error-meta lease reset. Fixture gates use a local Qwen-family tokenizer; together they verify that delta requests present the engine with the same token ids as a full render.

\section{Discussion and Design Tradeoffs}
\begin{figure}[t]
\centering
\includegraphics[width=0.98\textwidth]{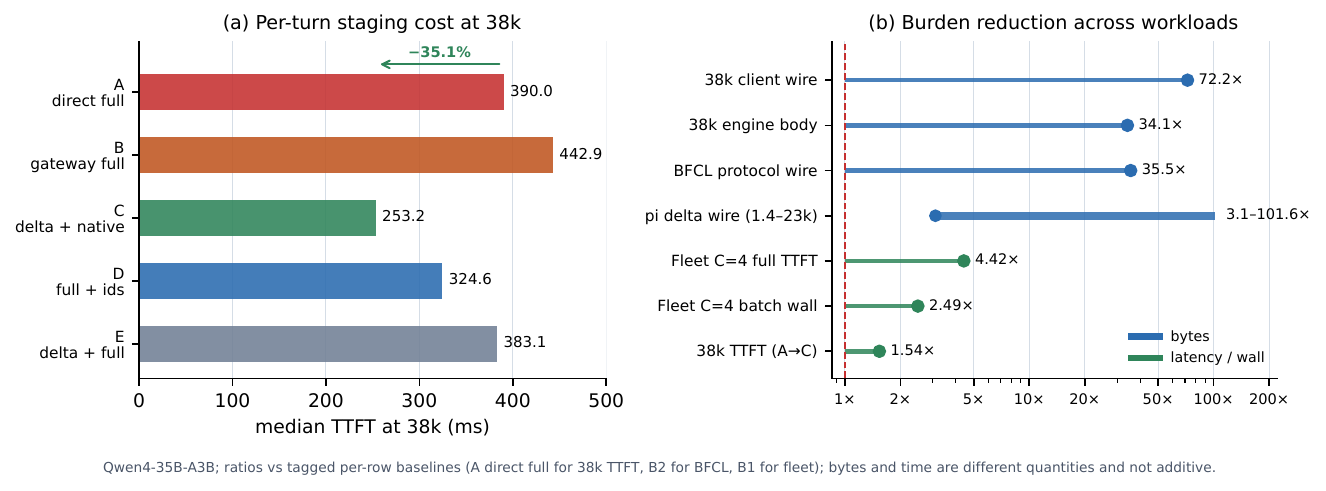}
\caption{Performance comparison and burden reduction (Qwen4-35B-A3B). (a) Median TTFT at 38k across protocol arms: A direct full, B full through gateway, C delta + native, D full messages + pre-tokenized ids, E delta with engine-rendered full messages. (b) Reduction ratios against per-row baselines (A for 38k TTFT, B2 for BFCL, B1 for fleet); bytes and time measure different quantities and are not additive; pi wire spans the 1.4--23k contexts.}
\label{fig:perf}
\end{figure}

\paragraph{Where the multi-turn burden goes.}
AgentSession removes protocol-controlled work from the multi-turn path, not GPU decode: the per-turn cost $T_{\text{turn}} = T_{\text{wire}} + T_{\text{gateway}} + T_{\text{prefill}} + T_{\text{decode}} + T_{\text{tool}}$ separates into terms that a session protocol can compress (wire, gateway rendering/control plane, redundant prefill staging) and terms it cannot (decode and tool execution). Figure~\ref{fig:perf}(a) makes this explicit at 38k: direct full resend (A) spends 390.0 ms before decode, a full request through the gateway (B) pays 52.8 ms more, and only the delta+native pair (C) reduces staging to 253.2 ms ($-35.1\%$); sending full messages while stripping only the wire (E: 383.1 ms) or omitting native splice (D: 324.6 ms) leaves much of the burden in place. Figure~\ref{fig:perf}(b) aggregates the resulting reductions across workloads: $72.2\times$ client wire and $34.1\times$ engine body at 38k, $35.5\times$ protocol wire on BFCL, $3.1$--$101.6\times$ delta-turn wire in real pi runs, and $1.54\times$/$2.49\times$/$4.42\times$ lower 38k TTFT, C=4 batch wall, and full-turn TTFT. The protocol thereby turns repeated per-turn transmission and staging into bounded, verifiable session state. Because 111k KV tokens cap running requests at six and steady decode is 46.5--50 ms/token, wire and gateway savings do not automatically become wall-time gains.

\paragraph{Why a protocol, not only a cache feature.}
Three design choices make the protocol reusable across harnesses and engines. First, the contract is defined over a canonical system definition $S$; a harness adapter that maps native prompts and tools into $S$ reuses the same delta, lease, and verification machinery subject to its token-level equivalence checks. Second, the default path is lossless and conservative: canonical closed token ids make append-only checks, lcp offsets, and strict equality O(1) hash/length operations, while mismatch, stale leases, or non-append-only rewrites fall back deterministically to full resync. Third, engine adoption stays light: the core diff is a one-line \texttt{session\_params} forward, and experimental capabilities (streaming direct-slot rewrite, \texttt{share\_history}) ride an out-of-tree plugin so that the default path remains unchanged. Decode-kernel optimization is complementary and outside the protocol's scope.

\begin{figure}[t]
\centering
\includegraphics[width=0.96\textwidth]{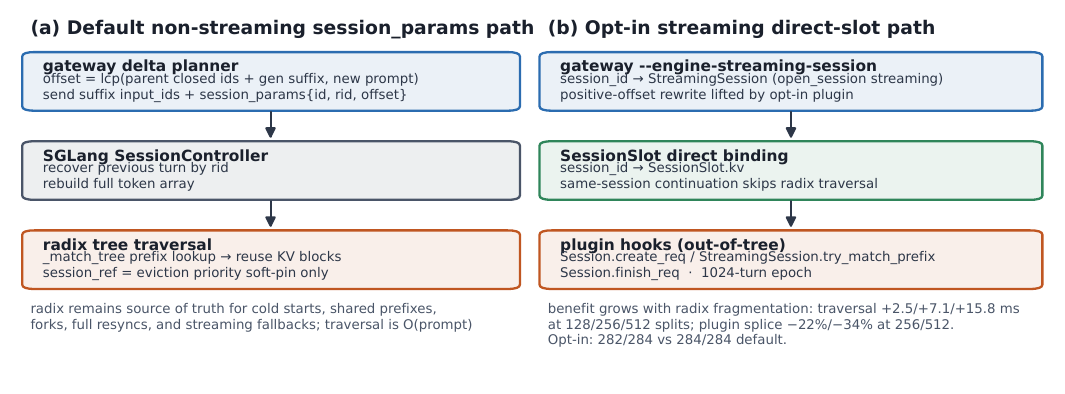}
\caption{Session identity and KV traversal. (a) The default non-streaming \texttt{session\_params} path rebuilds the token array and traverses the radix tree via \texttt{rid}; \texttt{session\_ref} only affects eviction priority. (b) The opt-in streaming path binds \texttt{session\_id} directly to a \texttt{SessionSlot} and lifts positive-offset rewrite through out-of-tree plugin hooks, with the radix tree retained for cold, shared, fork, and resync paths.}
\label{fig:sessionkv}
\end{figure}

\paragraph{Session identity and KV traversal.}
Figure~\ref{fig:sessionkv} contrasts how the two engine paths locate reusable KV. In the default non-streaming \texttt{session\_params} path, session identity does not directly address KV blocks: SGLang uses \texttt{rid} to recover the previous turn but rebuilds the token array and traverses the radix tree (session references only affect eviction priority). Streaming sessions provide a true \texttt{session\_id}$\to$\texttt{SessionSlot} binding that skips traversal; stock SGLang rejects positive offsets, which our opt-in plugin lifts. Direct-slot binding therefore optimizes intra-session traversal and becomes visible when the radix path fragments ($+2.5/+7.1/+15.8$ ms at 128/256/512 splits; plugin splice $-22\%/-34\%$ at 256/512); the radix tree remains the source of truth for cold starts, shared prefixes, forks, resyncs, and the default path. Streaming stays opt-in because it follows a different KV/prefill numerical path that flips two completion checks in one near-tie scenario (282/284 vs.\ 284/284, exact 0.0-nat tie); \texttt{share\_history} with the rewrite passes 284/284 in three runs but also remains opt-in.

\section{Related Work}
\paragraph{Prefix caching and LLM serving.}
PagedAttention/vLLM and SGLang RadixAttention manage KV blocks and reuse matching token prefixes \cite{kwon2023vllm,zheng2024sglang}; Prompt Cache makes modular prompt reuse explicit \cite{gim2024prompt}, while CacheBlend and CacheGen address non-prefix KV fusion and KV compression/streaming \cite{yao2025cacheblend,liu2024cachegen}. Parrot, Autellix, Preble, Mooncake, DistServe, Sarathi-Serve, and Llumnix contribute application/program-level abstractions, prefix-aware scheduling, disaggregation, chunked prefill, and priority scheduling \cite{lin2024parrot,luo2025autellix,srivatsa2024preble,qin2024mooncake,zhong2024distserve,agrawal2024sarathi,sun2024llumnix}; provider prompt caching and conversation-state APIs expose caches/history \cite{openai2024promptcaching,anthropic2024promptcaching,openai2025conversationstate}, and SGLang session parameters add pinning and continuation \cite{zheng2024sglang,sglang2025session}. These systems provide storage, scheduling, or product caching, but not a message-level session contract with append-only deltas, lease lifetime/admission/fork/tombstone semantics, strict token equivalence, and deterministic resync after mutation. \sys{} is a control plane over these primitives, not a replacement for the radix tree.

\paragraph{LLM agents, tool use and context management.}
ReAct, Toolformer, Reflexion, and ToolLLM established reasoning-acting loops, tool learning, verbal reflection, and large-scale API use \cite{yao2023react,schick2023toolformer,shinn2023reflexion,qin2024toolllm}; MemGPT and AIOS explore paged/virtual context and agent operating-system scheduling \cite{packer2023memgpt,mei2024aios}, and MCP standardizes tool/context connectivity \cite{anthropic2024mcp}. Agent frameworks and harnesses such as SWE-agent, OpenHands, and pi operate through chat-completion APIs and resend growing transcripts \cite{yang2024sweagent,wang2025openhands}. Our work differs by making session semantics explicit at the serving boundary and verifying equivalence at canonical message/tool boundaries; unlike agent-side memory or context-summary mechanisms, \sys{} binds the canonical token stream and KV lifetime to engine capabilities.

\paragraph{Agent benchmarks.}
Agent benchmarks cover repository repair, terminal use, tool-user dialogue, web/computer tasks, general assistants, function calling, and interactive apps \cite{jimenez2024swebench,openai2024sweverified,merrill2026terminalbench,yao2024taubench,liu2024agentbench,zhou2024webarena,xie2024osworld,mialon2024gaia,trivedi2024appworld}. We use BFCL multi-turn as a traffic/tool-call workload and pi as a real harness to measure serving overheads, not model capability.

\paragraph{GPU-side optimization.}
Kernel and serving work such as FlashAttention, memory-efficient attention, continuous batching, and speculative decoding targets GPU execution cost \cite{dao2022flashattention,shazeer2019fast,pope2023efficiently,leviathan2023fast,chen2023accelerating,cai2024medusa}; it is complementary to \sys{} and does not address transcript transmission, prefix-cache control, or session lifecycle.

\section{Threats to Validity and Limitations}
Our evaluation uses one model/server/harness and BFCL first-20 single runs; trajectories diverge, so fresh-token and wall observations are not controlled speedups. Protocol gates use a local Qwen-family tokenizer fixture; Qwen4 strict re-render checks cover 38k delta turns with echo disabled. Fleet evidence uses C$\le$4, two repeats (ablation three), excludes template-prime time, and cold rounds already reuse cached prefixes; gains are template-prewarm dominated. pi wall time is decode/tool-bound with $\pm$10\% swings. Hard-budget oversubscription can cause eviction/resync thrash (six sequential 32k sessions under a 120k budget produced nine evictions and zero stable survivors); admission backpressure is future work. Streaming opt-in has an exact 0.0-nat BF16 tie (282/284), and priority scheduling is not re-evaluated on Qwen4. The gateway is a single-process prototype with an in-memory journal and no authentication/TLS or crash recovery; \texttt{share\_history} remains opt-in.

\section{Conclusion}
\sys{} introduces a session protocol for agent serving: it makes a multi-turn conversation a first-class serving object instead of independent full-transcript requests, removing recurring wire, gateway-control-plane, and KV-lifecycle burdens across harnesses while leaving decode kernels complementary. On one A100 80GB with Qwen4-35B-A3B, it cuts 38k wire $72.2\times$, engine body $34.1\times$, and TTFT $35.1\%$; BFCL protocol wire $35.5\times$ with zero errors or resyncs; pi delta-turn wire $3.1$--$101.6\times$; and C=1--4 fleet batch wall $1.70$--$2.52\times$ and full-turn TTFT $3.51$--$5.55\times$. Token-level gates pass on the local fixture and strict Qwen4 re-render checks pass at 38k; decode and tool latency remain complementary.

\end{document}